\documentclass[a4paper,10pt,oneside,onecolumn,nonatbib]{elsarticle}

\makeatletter
\def\ps@pprintTitle{%
 \let\@oddhead\@empty
 \let\@evenhead\@empty
 \def\@oddfoot{\centerline{\thepage}}%
 \let\@evenfoot\@oddfoot}
\makeatother
\usepackage{amsmath}
\usepackage[utf8]{inputenc}
\usepackage{cite}

\usepackage{tabularx}
\usepackage{booktabs}

\usepackage{siunitx}
\usepackage{comment}
\usepackage{graphicx}
\usepackage{dcolumn}
\usepackage{bm}
\usepackage[T1]{fontenc}
\usepackage{hyperref}
\usepackage[normalem]{ulem}
\usepackage{doi}
\usepackage{subcaption}
\usepackage{bbm}

\usepackage[acronym]{glossaries-extra}
\setabbreviationstyle[acronym]{long-short}
\glsdisablehyper

\usepackage[capitalise]{cleveref}

\newacronym{daq}{DAQ}{data acquisition}
\newacronym{hpge}{HPGe}{high purity germanium}
\newacronym[shortplural={PGs},longplural=prompt gammas]{pg}{PG}{prompt gamma}
\newacronym{pgh}{PG}{prompt-gamma} 
\newacronym{pgi}{PGI}{prompt-gamma imaging}
\newacronym{snr}{SNR}{signal-to-noise ratio}
\newacronym{pmma}{PMMA}{poly(methyl methacrylate)}
\newacronym{hit}{HIT}{Heidelberger Ionenstrahl-Therapiezentrum}

\usepackage{xcolor}

\newif\ifanonymous
\anonymousfalse

\begin{document}
\begin{frontmatter}

\title{Experimental evaluation of silicon tracers as a method of online proton therapy monitoring}

\ifanonymous

\else
\author[a1,a4]
{Magdalena~Ko\l{}odziej\texorpdfstring{\corref{cor1}}{} 
}
\author[a2]{Stephan Brons}
\author[a3,a5]{Barbara Ko\l{}odziej-Czubacka}
\author[a1]{Katarzyna~Rusiecka}
\author[a1]{Aleksandra~Wro\'nska\texorpdfstring{\corref{cor1}}{}} 

\cortext[cor1]{Corresponding authors. E-mail addresses: magdalena.kolodziej@alumni.uj.edu.pl (Magdalena~Ko\l{}odziej), aleksandra.wronska@uj.edu.pl (Aleksandra~Wro\'nska)}
\address[a1]{Marian Smoluchowski Institute of Physics, Jagiellonian University, Krak\'ow, Poland}
\address[a4]{Institute of Medical Engineering, University of Lübeck, Lübeck, Germany.}
\address[a2]{Heidelberg Ion Therapy Center (HIT), Heidelberg, Germany}
\address[a3]{Brain Disease Centre, Medical University of Gdańsk, Gdańsk, Poland}
\address[a5]{Department of Adult Neurology, Faculty of Medicine, Medical University of Gdańsk, Gdańsk, Poland}

\fi
\date{\today}

\begin{abstract}
\textbf{Purpose:} To experimentally verify a proton therapy monitoring method, which is based on detecting characteristic prompt-gamma (PG) quanta originating from a beam-activated silicon tumour tracer, and to assess the method sensitivity to beam range shifts.\\
\textbf{Methods:} A PMMA phantom containing a tumour-mimicking insert with 2\% silicon mass concentration was irradiated with proton beams of increasing energies, corresponding to Bragg peak (BP) positions before, inside and after the insert volume. PG spectra were acquired with a high-purity germanium detector. The 1.78\,MeV silicon line was quantified to assess the number of PG quanta measured for each energy. The irradiation was then repeated with an additional 4-mm PMMA slab in front of the phantom, and the range shift resulting from such a modification was assessed.\\
\textbf{Results:} The silicon peak was clearly resolved for at least $3\times10^{11}$ protons. The measured silicon signal followed the simulated depth profile: it emerged when the BP entered the insert, increased with BP depth in the insert and decreased beyond the distal insert boundary. A beam range shift of 2.65$\pm$0.72\,mm was detected for the nominal 4\,mm.\\
\textbf{Conclusions:} This first experimental demonstration confirms that silicon tracers provide a characteristic, BP-position-dependent PG signal that is sensitive to range shifts. The required statistics and detector rate capability remain limitations, which could be mitigated by using faster detectors and an anti-Compton shield for background reduction.
\end{abstract}


\end{frontmatter}

\section{Introduction}
Proton therapy (PT) is an established method of cancer treatment. Its main advantage over the conventional X-ray radiotherapy is the dose conformality and better healthy tissue sparing. However, its full potential is yet to be exploited, because due to limited monitoring options safety margins need to be applied, which compromise the patient's benefit from PT. The problem of PT monitoring is being explored from various perspectives, though there is still no method of online PT monitoring applied routinely in clinics~\cite{Paganetti2021}. Parodi and Polf~\cite{Parodi2018} list three general-purpose methods for addressing \textit{in vivo} PT range verification: ion radiography and tomography~\cite{Johnson2017, Poludniowski2015},
positron emission tomography~\cite{Zhu2013, Bisogni2016}
and PG-based approaches~\cite{Richter2016, Bertschi2023, Berthold2023, Xie2017, Xie2020, Kolodziej2025}. The research presented here contributes to the latter one, however, it takes a less conventional approach: instead of retrieving the PG spatial distribution, it proposes selective delivery of a beam-activated tracer to the tumour volume and focuses on the PG spectrum, particularly on the characteristic peaks originating from tracer activation. Such a method can enable fast feedback on whether the BP is within the tumour volume, potentially improving the monitoring capabilities of PT.

Proton irradiation of a material can induce nuclear reactions resulting in the emission of PG rays with energies characteristic of the excited nuclear states of the reaction products. 
Assuming higher concentration of the tracer atoms in the tumour region than in the healthy tissue, and choosing the tracer element in such a way that the cross section for signal gamma quanta has a prominent maximum at very small proton energies, one can observe signal from the tracer only when the BP enters the tumour. PGs are good means to monitor PT, as they are emitted promptly after the beam-patient interaction, in principle allowing for a real-time information indicating whether the BP is in fact within the tumour volume. Earlier work in this field delivered a proof-of-concept showing that metallic nanoparticles can act as PG enhancers to aid beam range verification~\cite{Penninckx2021}. More recently, Cartechini et al.~\cite{Cartechini2023} examined the loading of tumours with $^{31}$P, $^{63}$Cu or $^{89}$Y tracers for proton therapy verification, combining Monte Carlo simulations with experimental work. They identified distinct gamma lines attributable to those tracers and established the maximum uncertainties on the PG count that would have to be satisfied in order to surpass the range accuracy currently achievable (2–3 mm)~\cite{HuesoGonzlez2018, Xie2017}. Another study in this field explored the feasibility of using zinc-doped iron oxide nanoparticles as tumour tracers, testing the tracer accumulation in the tumour in mouse models~\cite{IbezMoragues2023}. 
Nanoparticles have additionally been shown to serve as local centres of dose enhancement~\cite{Konefa2020}, with the underlying mechanism characterised in detail in~\cite{MoralesOrue2019, Kuncic2018}. This may constitute a supplementary advantage of the proposed method, since the dose would be enhanced within the nanoparticle-doped region, i.e. the tumour.

In an article by K\l{}\k{e}bowski et al.~\cite{Klebowski2025}, a thorough search for an optimal tracer is presented. There, titanium and silicon nanoparticles were selected as the optimal tracer candidates in terms of stability, toxicity, the capacity to emit PG exclusively under proton irradiation, and characteristic PG energies that do not coincide with those of elements abundant in human tissue; the biological aspects of these tracers were examined in detail, determining their toxicity at different concentrations in tissue. Moreover, it was demonstrated by means of simulation that the tracer signal should be significant for both tracer species. The magnitude of the tracer signal for a set of BP positions both inside- and outside the tumour has also been examined. The findings of that study largely provide basis for the research presented here. 

In this paper, we verify the simulation study of K\l{}\k{e}bowski et al.~\cite{Klebowski2025} by means of experimental test in clinical conditions and we quantify the effect. Moreover, the ability of the method to detect the beam range shift in PT is assessed. 

\section{Materials and methods}
\label{sec:materials-methods}
\subsection{Experimental setup components}
\begin{figure}[!htb]
\centering
\includegraphics[width = 0.9\textwidth]{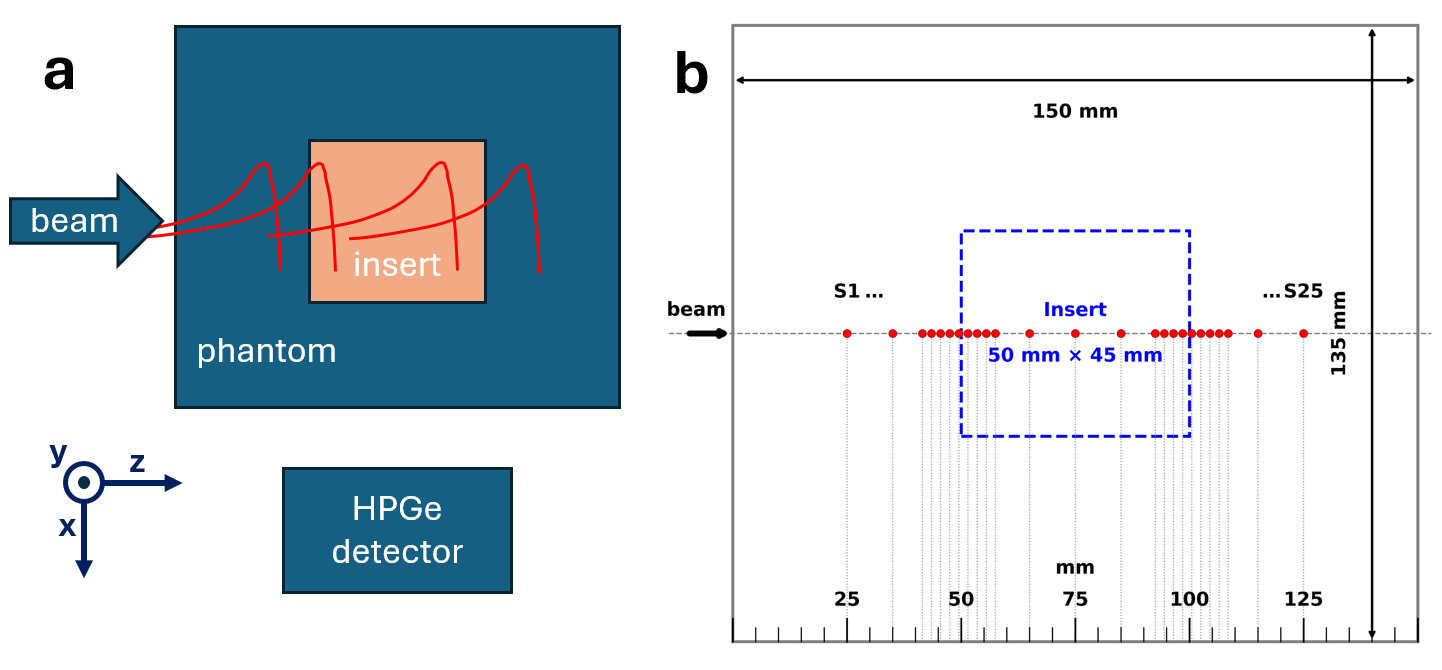}
\caption{(a) Experimental setup scheme (dimensions are not up to scale); (b) Phantom with dimensions, along with the irradiation plan. The insert is marked in blue dotted line, the irradiated beam spots are marked with red points, labeled S1-S25. All the irradiated spots lay along the central axis of the phantom.}
\label{fig:expSetupIrrPlan}
\end{figure}

The experimental setup consisted of a phantom mimicking human tissue with a tumour, a \gls{hpge} detector and a \gls{daq} system. The experimental setup scheme is depicted in Figure~\ref{fig:expSetupIrrPlan}a, along with proton beam direction and several example BPs. The components are presented in detail in the following sections.

\subsection{Tracers}
In a previous study~\cite{Klebowski2025}, silicon and titanium were selected as the most promising tracer candidates, therefore these two elements were tested experimentally. The following chemical compounds were used: tetraethyl orthosilicate for silicon and titanium(IV) n-butoxide for titanium. 
\subsubsection{Phantom}
The phantom (see Figure~\ref{fig:expSetupIrrPlan}b) was a 15\,cm $\times$ 13.5\,cm $\times$ 13.5\,cm poly(methyl methacrylate) (PMMA) cuboidal block with a centrally located void of 5\,cm $\times$ 4.5\,cm $\times$ 4.5\,cm, where an insert was placed. The insert was a polyoxymethylene (POM) container of 1-mm thick walls, which was filled with liquid mer (methyl methacrylate, 99\%, stabilized) mixed with appropriate compound in such proportion that the desired tracer element concentration is reached. The phantom served as a simplified model of a human head with a tumour; the tumour volume had admixture of tracer element. Uniform distribution of the tracer elements in the insert volume were ensured by stirring the container contents prior to measurement. There were two experiment stages: preliminary and energy scan measurements. In the preliminary stage (see Section~\ref{sec:preliminaryMeasurements}), several insert compositions were tested: 
\begin{itemize}
    \item 100\% tetraethyl orthosilicate, resulting in 13.5\% silicon mass concentration in the insert (composition A),
    \item 100\% titanium(IV) n-butoxide, resulting in 14.1\% titanium mass concentration in the insert (composition B),
    \item 85\% methyl methacrylate, 15\% tetraethyl orthosilicate, resulting in 2\% silicon mass concentration in the insert (composition C).
\end{itemize}
Compositions A and B had the maximum possible tracer mass concentration for the chosen compounds. They were tested to see whether the tracer signal is observable in the spectrum and of sufficient quality. This was not the case for the titanium, so further tests with this tracer were abandoned in favour of the silicon tracer. Composition C, which was used in the energy scan measurements, had the target element concentration of 2\%. According to the simulation study~\cite{Klebowski2025} at such concentration the tracer signal should be significant. A cell study with FeSi nanoparticles described therein did not exclude using such concentration. Note that in the experiment described here, no nanoparticles are used: tetraethyl orthosilicate is applied in its liquid, molecular form. Silica nanoparticles would only form upon hydrolysis and condensation of tetraethyl orthosilicate.

\subsubsection{\gls{hpge} detector}
A coaxial, n-type \gls{hpge} detector was used, of similar design as described in~\cite{Eberth1996}. It was powered with +3\,kV with Ortec 659 Bias Supply module (which also powered the preamplifier with 5\,V) and cooled with liquid nitrogen. The gamma detection efficiency, as determined by Kelleter et al.~\cite{Kelleter2017}, was 3.9\% and 2.5\% for the 4.44\,MeV and 6.13\,MeV gamma energies, respectively.

\subsubsection{\gls{daq} system}
A 16k Digital Multi-Channel Analyser DT5770 by CAEN~\cite{DT5770manual} was used to acquire the data. The device is well suited for spectroscopic measurements, i.e. using detectors of good energy resolution such as the~\gls{hpge} used in this study. The analyser features a shaping amplifier and a peak sensing ADC. It takes preamplified signal from the \gls{hpge} as an input. Moreover, it features an FPGA with real-time digital pulse processing capability. The analyser was operated in a pulse height analysis mode. It is offered with dedicated software~\cite{mc2analyzer}, capable of plotting real-time energy spectra and live spectral analysis, including peak statistics in regions of interest.

\subsection{Experiment}
\subsubsection{Proton beam facility}
The experiment was performed in the experimental room of \gls{hit}. The beam setting in the experimental room is identical as in the two horizontal beam treatment rooms, so the experiment was conducted in clinical conditions. Several ion species are offered there, but this study focuses on protons only. Smallest available beam width was chosen for all the presented measurements. For the preliminary measurements the beam intensities tested were $4\times10^8$ and $3.2\times10^9$ protons/s, while for the energy scan measurements they were $1.2\times10^9$ and $3.2\times10^9$ protons/s (details of these measurements are provided in Sections~\ref{sec:preliminaryMeasurements} and~\ref{sec:mainMeasurements}).
\subsubsection{Method}
\begin{figure}[!htb]
\centering
\includegraphics[width = 0.9\textwidth]{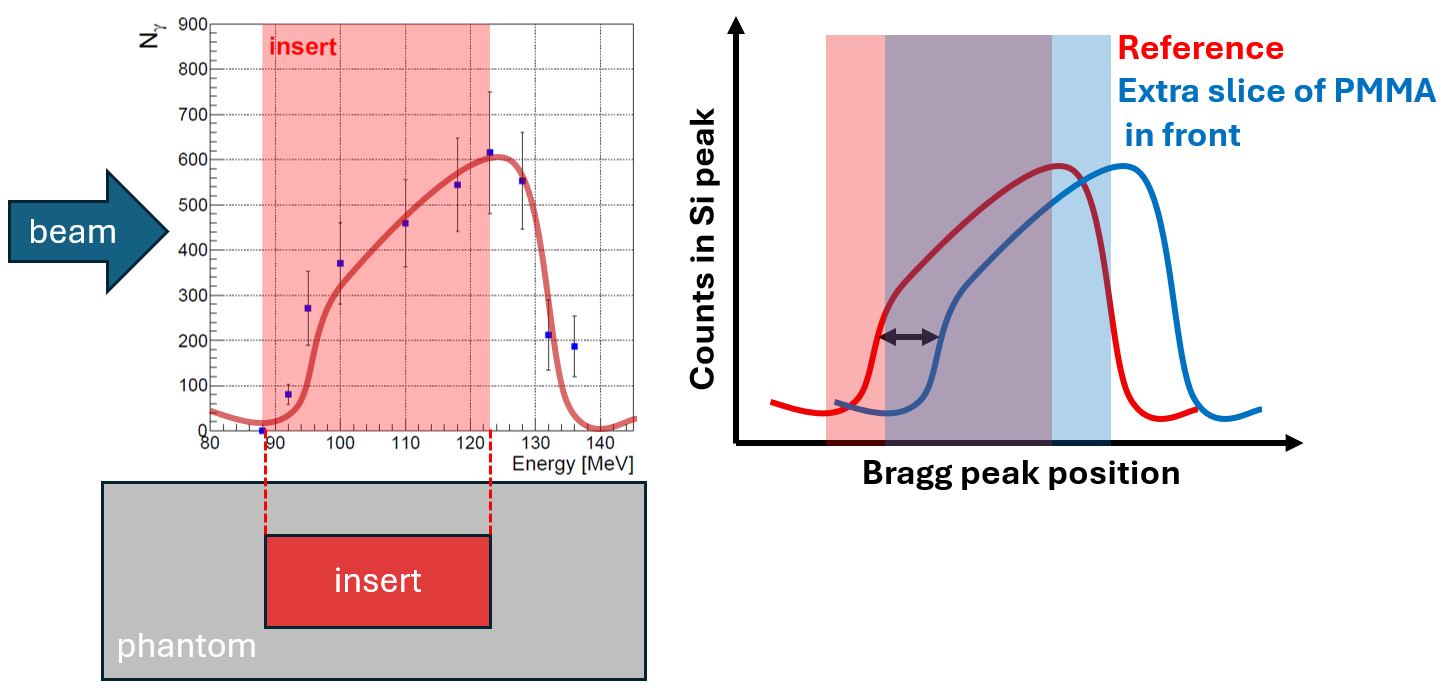}
\caption{Illustration of the beam range shift test method. Image on the left was adapted from~\cite{BKthesis}. Left: simulated profile for Si-admixtured insert, the insert region was marked in red. Datapoints for selected BP positions, overlaid with an illustrative curve showing the approximate trend of the increase of the Si signal with change of BP position. Right: illustration of the expected behaviour when a slice of PMMA is added. Expected beam range shift marked with an arrow.}
\label{fig:method}
\end{figure}

The phantom was irradiated with increasing beam energies according to the plan in~Section~\ref{sec:irradiationPlan}. We focused on the spectrum region where the characteristic silicon peak of 1.78\,MeV was expected and quantified the number of events forming the peak ($N_{\gamma}$). The experimentally determined dependence of $N_{\gamma}$ vs. beam energy was confronted with the one predicted by simulations (see~Figure~\ref{fig:method}, left panel). We expect that, when increasing the beam energy, the tracer signal appears only when the beam first reaches the tumour, then $N_{\gamma}$ increases further with increasing depth of the BP in the tumour, and finally a falloff in the dependence is expected when BP moves past the tumour, due to the smaller cross section for signal gamma production for higher proton energies. The magnitude of silicon signal can thus provide the information about the BP position with respect to the tumour boundaries. The same irradiation plan was then reapplied to a modified phantom with an extra 4-mm slice of PMMA added in front of the insert, from the beam side, introducing a beam range shift. The goal of these measurements was to estimate the sensitivity of the method to range deviations in PT. We do it by calculating a relative shift of the two depth profiles of the tracer signals, as illustrated in the right panel of~Figure~\ref{fig:method}.

\subsubsection{Experimental setup}
\begin{figure}[!htb]
\centering
\includegraphics[width = 0.9\textwidth]{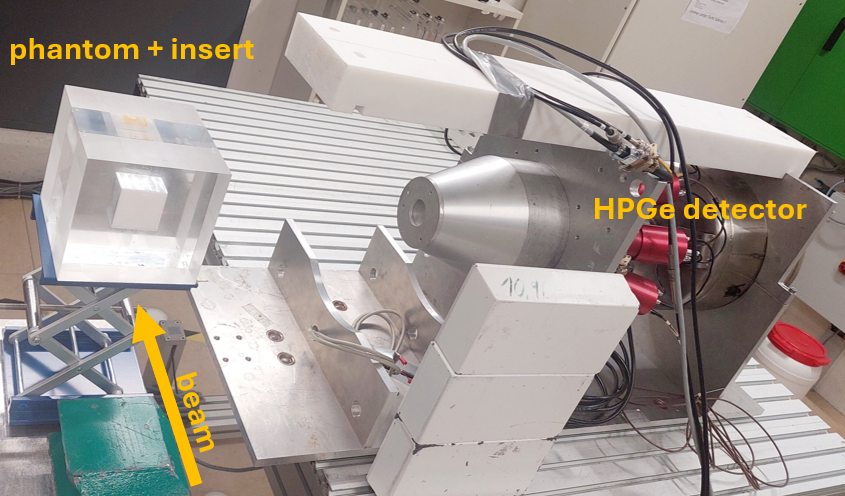}
\caption{A photo of the experimental setup in the experimental room of \gls{hit}. Direction of the beam is marked with an arrow. Phantom, insert and the HPGe detector are labelled.}
\label{fig:expSetupPhoto}
\end{figure}

The experimental setup is presented in~Figure~\ref{fig:expSetupPhoto}. 
The phantom was centered with respect to the beam isocentre. The detector was placed horizontally, to the side from the phantom, 43 cm from the beam axis, perpendicular to it, facing the beam isocentre. The detector was shielded from the beam nozzle by a 5-cm-thick layer of lead bricks to reduce background radiation originating from the incoming beam. An anti-Compton shield was mounted in the setup (red cylinders in~Figure~\ref{fig:expSetupPhoto}), but not used in any of the presented measurements due to a technical problem. Most parts of the support structure holding the detector were made of aluminum.

\subsubsection{Irradiation plan and its calculation}\label{sec:irradiationPlan}
The irradiation plan (see Figure~\ref{fig:expSetupIrrPlan}b) for the energy scan measurements was designed for testing the changes in detected signal with change of the BP position in the phantom. 
Therefore, all the planned beam spots were located along one line, which was the axis of the cuboidal PMMA phantom with the Si insert. The transverse beam spot position was the same for all spots, while the spot position along the beam axis was changed by modifying the beam energy. The irradiation started at the depth of 25\,mm in the phantom and was repeated every 10\,mm, while in the critical regions close to the insert borders (where the changes in the magnitude of the Si signal were expected) the sampling was denser, every 2\,mm. For exact BP position values, see Table~\ref{tab:spots}. The irradiation plan was calculated using the SRIM software~\cite{srim}.
\begin{table}[ht]
\centering
\caption{List of irradiated spots and their depth along the phantom central axis, along the beam direction. 0\,mm corresponds to the front wall of the phantom.}
\begin{tabular}{c|c || c|c}
\textbf{Spot No.} & \textbf{Position (mm)} &
\textbf{Spot No.} & \textbf{Position (mm)} \\
\hline
Spot 1  & 25      & Spot 14 & 77.9 \\
Spot 2  & 35      & Spot 15 & 82.3 \\
Spot 3  & 41.7  & Spot 16 & 83.9 \\
Spot 4  & 43.7  & Spot 17 & 85.5 \\
Spot 5  & 45.7  & Spot 18 & 87.1 \\
Spot 6  & 47.7  & Spot 19 & 88.6 \\
Spot 7  & 49.8 & Spot 20 & 90.9 \\
Spot 8  & 51.5  & Spot 21 & 92.9 \\
Spot 9  & 53.1  & Spot 22 & 94.9 \\
Spot 10 & 54.7  & Spot 23 & 96.9 \\
Spot 11 & 56.3  & Spot 24 & 105.3 \\
Spot 12 & 62.1 & Spot 25 & 115.3 \\
Spot 13 & 70 &           &          \\
\end{tabular}
\label{tab:spots}
\end{table}

\subsubsection{Preliminary measurements}\label{sec:preliminaryMeasurements}
Several parameters were optimized experimentally: a good tradeoff between the collected statistics and reasonably low dead time was achieved for the phantom-detector distance of 43\,cm. Tests with maximum possible tracer concentrations were conducted, to confirm that the characteristic peaks are observed with sufficient energy resolution. Then, for the desired 2\% Si concentration (Ti tracer was rejected after the preliminary measurement) a statistics scan was done to determine the minimum statistics at which the peak originating from Si starts to emerge from the background. Behaviour of the detector with two different beam intensities ($4\times10^8$ and $3.2\times10^9$ protons/s) was compared, to observe if and by how much its performance deteriorates with increased rates.

\subsubsection{Energy scan measurements}\label{sec:mainMeasurements}
Having determined the optimal measurement conditions, energy scans in two variants were performed, with the goal of characterizing the tracer signal and assessing the method sensitivity to phantom structural changes. In the reference (hereafter referred to as ref.) energy scan, the irradiation plan (see Tab.~\ref{tab:spots}) was executed on the phantom with 2\% Si admixture in the insert and beam intensity $1.2\times10^9$~protons/s. In the test (hereafter referred to as tst.) energy scan, a 4-mm slice of PMMA was added in front of the phantom and the same irradiation plan was applied, to see whether we are able to detect a beam range shift on the plot of counts in Si peak vs. PMMA-equivalent range. The PMMA-equivalent range is the range of protons at the nominal beam energy (calculated with SRIM) in PMMA, which corresponds to the depth the beam would reach if the phantom was made entirely of PMMA. 
While the intensity in the reference scan was $1.2\times10^9$~protons/s, the intensity in the test scan had to be increased to $3.2\times10^9$~protons/s, due to time constraints. This difference was accounted for in the offline data analysis afterwards, as described in~Section~\ref{sec:saturationCorrection}. 

\subsection{Data analysis}
\subsubsection{Preprocessing}
The energy resolution of the detector, defined as $\sigma/\mu$ from a fit of a Gaussian on a linear background to a given peak, was determined for the two characteristic peaks: 511\,keV and 6.13\,MeV to be 0.88(2)\% and 0.097(3)\%, respectively. The spectra were energy-calibrated using the mean positions ($\mu$) of these two peaks, assuming linear response of the detector.
\subsubsection{Fitting the Si peak}
\begin{figure}[!htb]
\centering
\includegraphics[width = 0.9\textwidth]{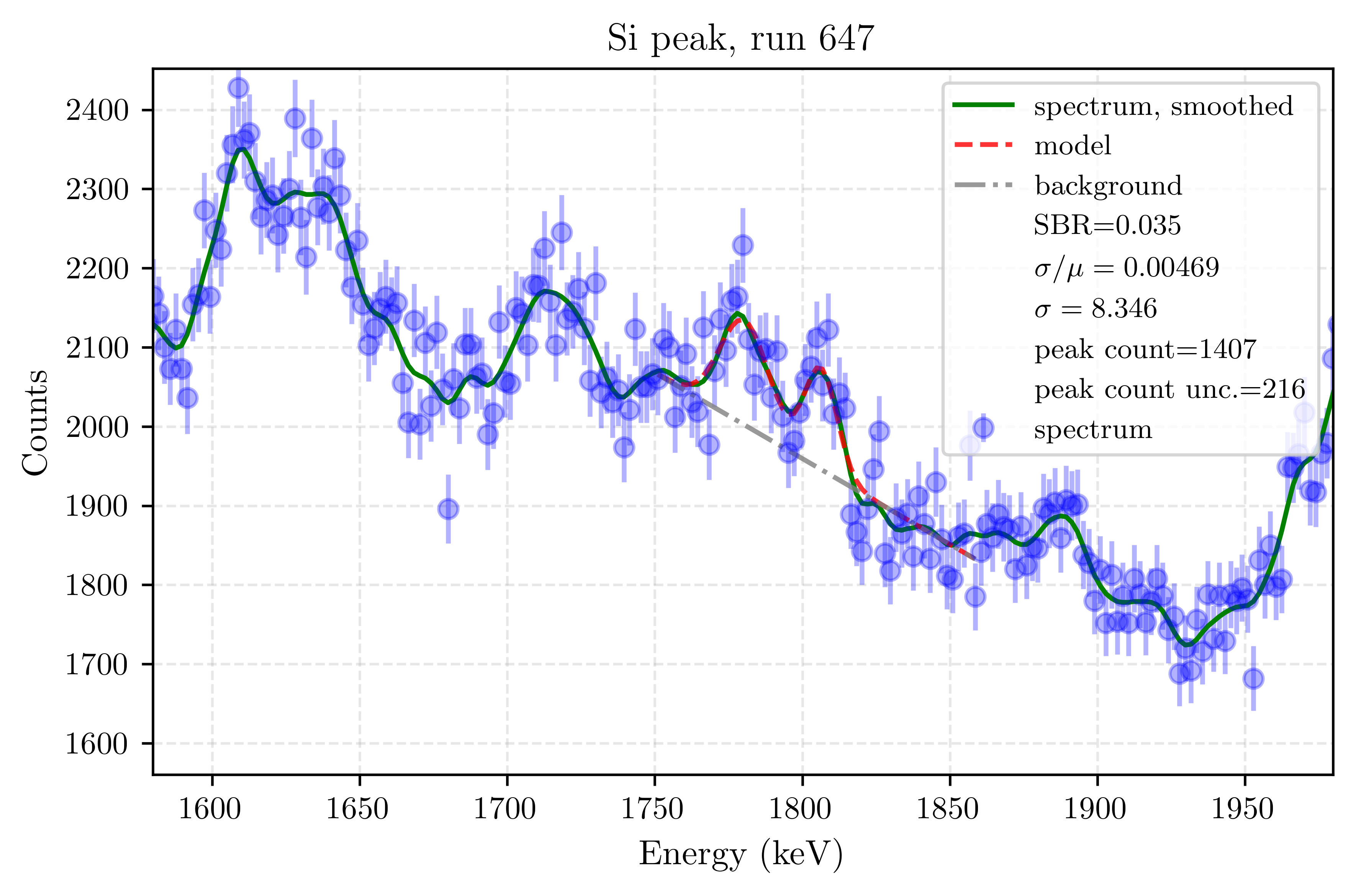}
\caption{Example spectrum for spot 11, $3\times10^{11}$ protons, zoomed to the Si peak region, with fits.}
\label{fig:exampleSpectrum}
\end{figure}

After calibrating the spectra, the region of 1.58\--1.98\,MeV, i.e. of the expected Si peak, was carefully analyzed. A sample spectrum from spot 11, where the BP was located in the insert, is presented in Figure~\ref{fig:exampleSpectrum}. Near the Si peak at 1780\,keV, another peak was observed around 1810\,keV. As it partially overlapped with the Si peak and could thus influence the count of Si-originated PGs, it was investigated further.  
The possible origin of this peak can be a characteristic line of 1808.7\,keV originating from $^{26}$Mg produced in surrounding materials, especially aluminum, via neutron-induced reactions. These reactions have been studied in~\cite{Belhout2007}. As aluminum is abundant in the setup, as can be seen in~Figure~\ref{fig:expSetupPhoto}, we suspect this is the source of the additional peak. 
What confirms this assumption is that the second peak shows little or no correlation with the silicon peak; it was also seen in the runs in which a silicon tracer was absent. 

Several methods of $N_{\gamma}$ estimation were tested. A fit of a double Gaussian on linear background turned out to give the most stable behaviour across irradiation spots - there, the $N_{\gamma}$ was defined as an integral of the lower-energy Gaussian in the 3$\sigma$ range minus the integral of the linear background in the same range. Prior to fitting, the spectra were smoothed with the Gaussian filter method, with the standard deviation of the Gaussian kernel of 3.84\,keV.

The peak quality measures used were signal-to-background ratio (SBR), defined as integral of Gaussian over integral of line fit, as well as energy resolution.

\subsubsection{Saturation correction}\label{sec:saturationCorrection}
\begin{figure}[!htb]
\centering
\includegraphics[width = 1.0\textwidth]{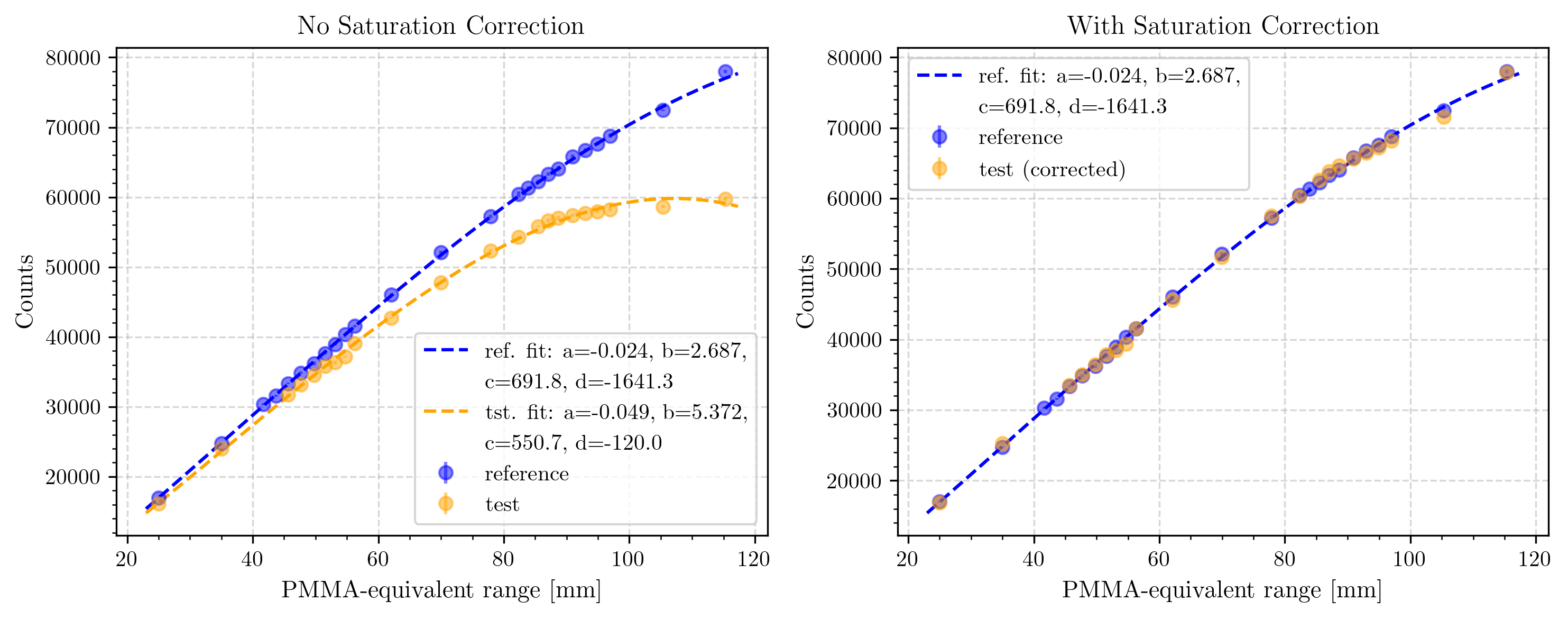}
\caption{Saturation correction. Left: total counts in the fixed region around the Si peak with the 3\textsuperscript{rd} degree polynomial fits. Right: total counts with the test energy scan corrected for saturation with respect to the reference energy scan.}
\label{fig:saturationCorrection}
\end{figure}

Both energy scans experienced saturation (i.e., reduced efficiency due to dead time effects) for the more distal spots, the higher-intensity scan to larger extent (see~Figure~\ref{fig:saturationCorrection}, left panel). Therefore, a relative saturation correction was needed so that the two energy scans are comparable.  A polynomial of 3\textsuperscript{rd} order was fitted to both scans, then the test scan was adjusted to the reference one. The obtained correction factors for the test scan were used throughout the further analysis steps.

\subsubsection{Beam range shift quantification}\label{sec:shiftQuantification}
To quantify the beam range shift, we perform a two-step procedure. First, we interpolate the reference energy scan data with certain degree of smoothing to obtain a template $f_{\mathrm{ref.}}(x)$. Then, we fit this template to the test energy scan data with free parameters $A$ and $s$:
\begin{equation}
    f_{\mathrm{tst.}}(x) = A\cdot f_{\mathrm{ref.}}(x-s),
\end{equation}
where $A$ is a vertical scaling factor and $s$ is the beam range shift. The uncertainty of the latter was considered a measure of the method sensitivity to beam range shifts.

\subsubsection{Template smoothing optimization and stability}\label{sec:smoothingOpt}
The data from both reference and test energy scans suffered from significant statistical fluctuations, thus a certain degree of smoothing of the template function (defined in~Section~\ref{sec:shiftQuantification}) was necessary. The smoothing was performed with the Gaussian filter with standard deviation of the Gaussian kernel ($\sigma_{\mathrm{smoothing}}$), expressed in units of data points. It should be noted that the smoothing procedure was only applied to obtain a reliable shape of the template function to describe the data trend in Figure~\ref{fig:shift}, the data points in this figure are not smoothed.

\begin{figure}[!htb]
\centering
\includegraphics[width = 0.9\textwidth]{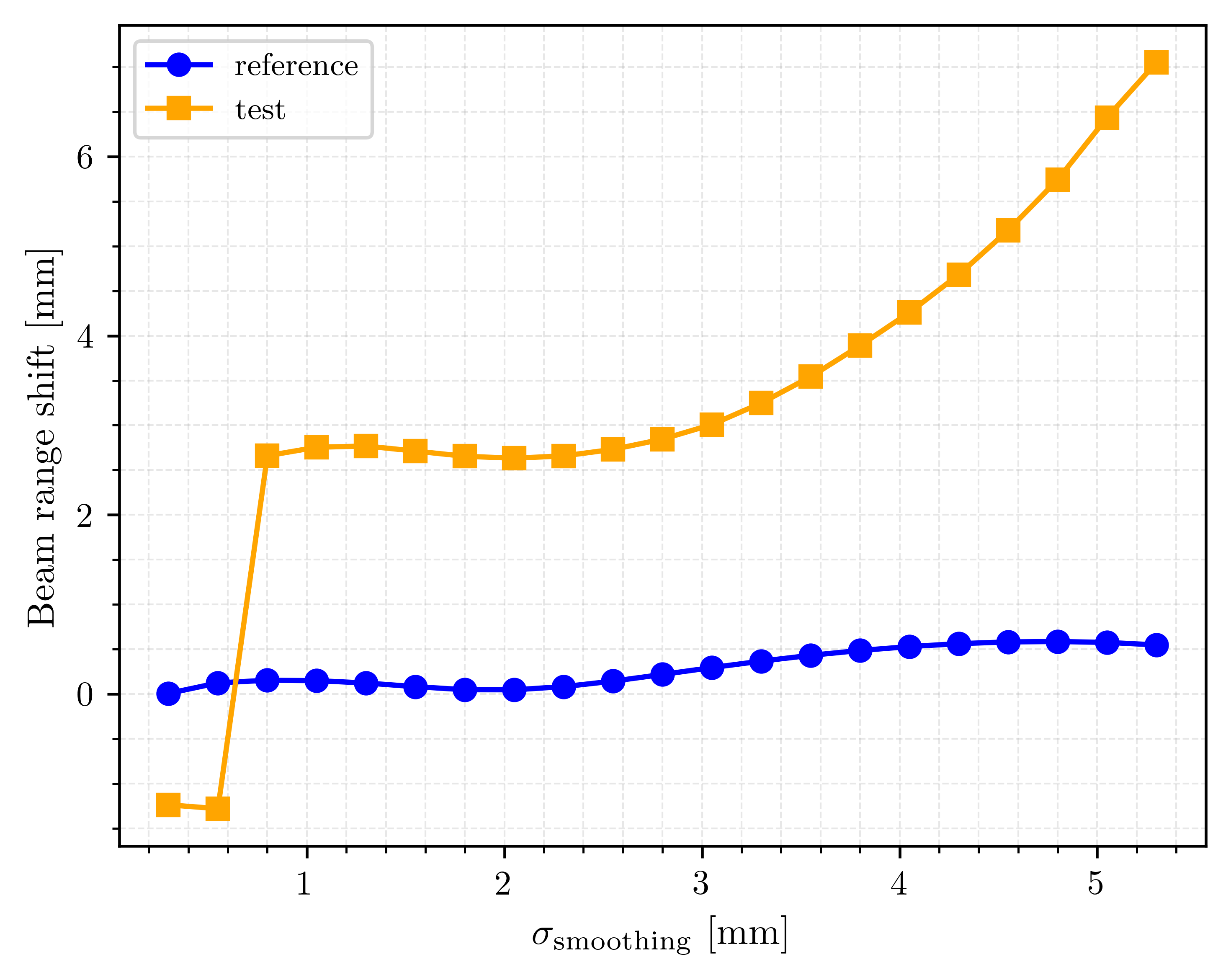}
\caption{Template smoothing stability test. Detailed description in the text.}
\label{fig:smoothingStability}
\end{figure}

We determined the free parameters of the template fit for a range of $\sigma_{\mathrm{smoothing}}$ of 0.3-5.3, in 0.25 steps (see~Figure~\ref{fig:smoothingStability}). One can see that the beam range shift (i.e., the difference between the reference and test data) reaches reasonable, stable values in the region of $\sigma_{\mathrm{smoothing}}=$1-2. Below this region the shift is negative, which comes from the template fitting "too well" to the reference energy scan data and therefore failing to accurately fit to the test data. Above this region, the shift of the test data grows with growing smoothing parameter, which is a sign of oversmoothing. It should be noted that for the reference series, the values of beam range shift are not exactly 0 for the larger $\sigma_{\mathrm{smoothing}}$ values - this is because the shift parameter was fixed to 0 for the lowest tested smoothing level and then calculated relative to this value for all remaining smoothing levels. This allows for an additional quality test: any larger deviation from 0 is a sign of unfavourable effects, in particular oversmoothing. For the reference curve in~Figure~\ref{fig:smoothingStability}, it can be observed that while the range shift value remains close to 0 in the  $\sigma_{\mathrm{smoothing}}$ range of 0-2.5, for higher smoothing parameter values the shift starts to increase, which confirms that oversmoothing occurs there.

\section{Results}
\subsection{Preliminary measurements}
The intensity comparison showed that for the lower beam intensity ($4\times10^8$~protons/s), the obtained SBR is higher than for the higher beam intensity ($3.2\times10^9$~protons/s) - 0.175 vs. 0.108, respectively.
As the \gls{hpge} detector is relatively slow, the effect was expected. Nevertheless, the peaks are still clearly visible, and $3.2\times10^9$~protons/s is the highest clinically used intensity at \gls{hit}. 
In the statistics scan, it was established that in this particular experiment a sufficient signal statistics was achieved with not less than $3\times10^{11}$ protons impinged on the target. The criterion was that the Si peak counts uncertainty is less than 25\% of the peak counts.

\subsection{Energy scan measurements}

\begin{figure}[!htb]
\centering
\includegraphics[width = 0.9\textwidth]{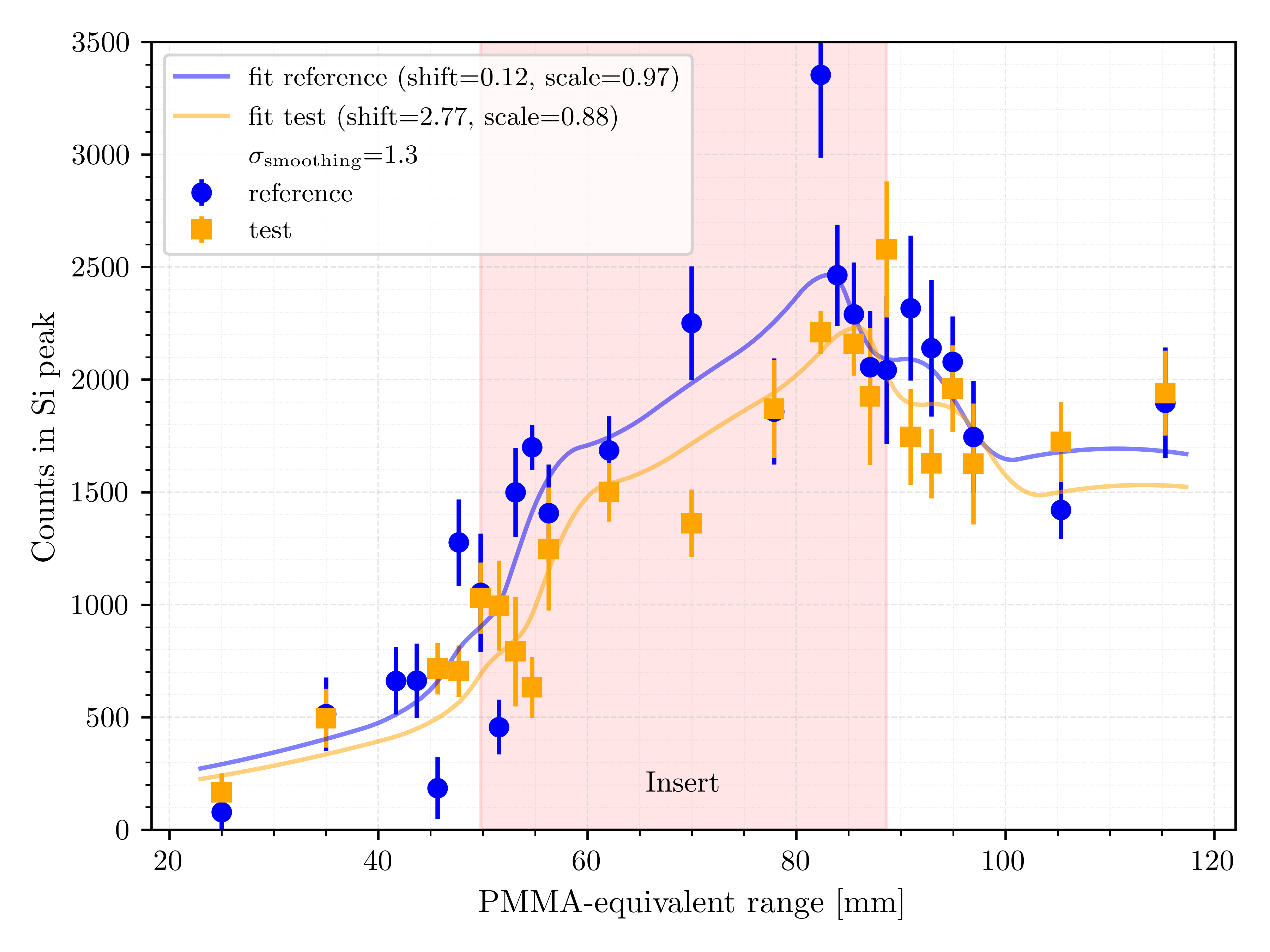}
\caption{A profile of Si signal vs. PMMA-equivalent range in the phantom. Data with and without extra PMMA slice in front (test and reference series, respectively). Shift between profiles visible. Red vertical lines mark the borders of the phantom.}
\label{fig:shift}
\end{figure}

Figure~\ref{fig:shift} illustrates the dependence of $N_{\gamma}$ on the PMMA-equivalent range of protons in the phantom, for both energy scan data series with and without the additional 4-mm PMMA slice in front of the phantom, along with fits described in~Section~\ref{sec:shiftQuantification}. 
Firstly, one can observe that for both data series, the magnitude changes of the Si peak signal predicted by simulations are confirmed experimentally. Secondly, template fit yielded the beam range shift of  2.65$\pm$0.72\,mm between the two profiles. The uncertainties were calculated with the total differential method.
\section{Discussion}
A new method of PT monitoring by means of beam-activated Si tumour tracer has been verified experimentally for the first time. The characteristic signal coming from the Si tracer was observed and quantified. The system has proven capability of detecting a beam range shift induced by adding a slice of PMMA on the way of the beam, although the shift was underestimated: the actual shift was 4\,mm, while the detected one was 2.65$\pm$0.72\,mm. This fact suggests that further studies and more work on fine-tuning of the method are needed, but the current results are encouraging. The range shift values were also stable across a certain range of smoothing parameter values, indicating robustness of the method. One needs to note that due to very limited time available for beam tests, only two energy scans were conducted, at different beam intensities, which might have introduced some systematic uncertainties. Therefore, a more thorough experimental campaign at consistent experimental conditions would certainly strengthen the conclusions about the method's performance.

Several challenges still need to be addressed on the way to clinical application. The \gls{hpge} detector is relatively slow, which makes it challenging to operate under high, clinical rates. One needs to take special care of proper detector shielding and reasonable distance from the irradiated sample.

The statistics collected was relatively low, even though the number of impinged protons was about three order of magnitude higher than the clinically relevant $10^8$~protons/spot. That effect can be partially mitigated by summing over energy layers or increasing the number of detectors.

A working anti-Compton shield would be very beneficial to improve signal-to-background ratio, resulting in better statistical significance of the signal and thus potentially allowing for seeing the tracer signals already at lower statistics. 
A further improvement would be to use a newer model of a HPGe detector~\cite{Ginsz2023}, as significant technological improvements have been introduced in recent years in terms of rate capability. Another option would be to use a segmented detector~\cite{Vetter2007}.

Due to struggle with rate capability of a \gls{hpge} detector observed in synchrotron conditions, the solution is not well suited for more demanding modalities like cyclotron or FLASH. 

We decided to leave the insert contents in fluid state, as previous curing attempts have resulted in non-uniform tracer distribution throughout the insert volume. We acknowledge the silica nanoparticles form only after curing, but for this particular study we prioritized the tracer concentration uniformity for reliable signal intensity results. 

In spectral analysis, we tested also fitting a single Gaussian, but due to the interference from the neighbouring peak it failed to fit accurately for some spots. Changing the background model to exponential also did not improve the result, as it lacked stability across spots. We also attempted estimating the beam range shift based on the total counts in the Si peak region across spots, but due to the dominant background contribution it was not successful.
 One systematic effect that results from the chosen method of fitting the template function and its smoothing (see Section~\ref{sec:smoothingOpt}) is that different smoothing levels lead to a certain spread of beam range shift values within the plateau region. The standard deviation of the beam range shift values within the plateau was estimated to 0.02\,mm.

In principle, we have online signal detection capabilities with the device software. The performance of this method was not tested though due to time constraints and the fact that we prioritized characterization of the Si signal behaviour, not the ability to register it in real time. However, this possibility remains open and can become a strong point of the presented method.

\section{Conclusions}
The feasibility of a new method of PT monitoring with tumour tracers was evaluated experimentally in clinical conditions. We irradiated a PMMA phantom with a tracer-admixtured insert, serving as a model of human tissue with a tumour. For a set of irradiation spots both inside and outside the insert, we measured and quantified the signal coming from beam-induced activation of the tracer particles. We experimentally confirmed the shape of the silicon tracer profile predicted by simulations. In an additional energy scan (following the same irradiation plan) we also added a slice of PMMA in front of the phantom, modelling an anatomical change, and examined whether the method is capable of detecting a beam range shift resulting from such a change. The shift detected was 2.65$\pm$0.72\,mm, which is somewhat underestimated as the actual shift was 4\,mm. However, given the limitations of this particular experiment like a lack of Compton shielding of the detector, this result is still expected to improve. Importantly, thanks to the fast acquisition software, the Si signal can in principle be observed and quantified in real-time. The methods' strength lies in providing a fast, binary signal whether or not the BP has reached the tumour, serving as a measure of verifying the quality of applied treatment and its agreement with the treatment plan, particularly in clinical scenarios where the BP stops early in the tissue. Despite certain restrictions, we experimentally demonstrated feasibility of a new method of PT monitoring, pointing out ways of possible and significant improvement.

\ifanonymous
\vspace{5mm}
\else
\section*{Acknowledgements}
The presented work was supported by the Polish National Science Centre grant No. 2023/49/N/ST2/02773. The time on the beam was financed with HITRI+ grant (agreement No. 101008548) of EU Horizon2020.


\fi
\bibliographystyle{paper}
\bibliography{main}

\end{document}